\documentclass[conference]{IEEEtran}

\usepackage{cite}
\usepackage{amsmath,amssymb,amsfonts}
\usepackage{algorithmic}
\usepackage{graphicx}
\usepackage{textcomp}
\usepackage{xcolor}
\usepackage{url}
\usepackage{csquotes}
\usepackage[most]{tcolorbox}
\usepackage{hyperref}
\usepackage{xurl} 

\newtcolorbox{rqanswer}[1]{
  enhanced,
  breakable,
  colback=gray!10,
  colframe=gray!60,
  boxrule=0.5pt,
  arc=1pt,
  left=4pt, right=4pt, top=3pt, bottom=3pt,
  fontupper=\small,
  detach title,
  title={Answer to RQ#1:},
  fonttitle=\bfseries,
  coltitle=black,
  before upper={\tcbtitle\ }
}

\begin{document}

\title{Generate First, Fix Together: A Future for Open Source? Insights from Mining the Agentic Development of ArtCraft}

\author{\IEEEauthorblockN{Dominik Sobania}
\IEEEauthorblockA{\textit{paluno -- The Ruhr Institute for Software Technology} \\
\textit{University of Duisburg-Essen}\\
Essen, Germany \\
dominik.sobania@uni-due.de}
\and
\IEEEauthorblockN{Martin Briesch}
\IEEEauthorblockA{\textit{Johannes Gutenberg University Mainz}\\
Mainz, Germany \\
briesch@uni-mainz.de}
}

\maketitle

\begin{abstract}
ArtCraft is an open-source project in which a small core team used coding agents to build replicas of widely used commercial applications. After reports in forums and tech media, hundreds of external contributors joined, many of them using agents themselves. We mine the GitHub repositories of the first 13 apps, classify contributions as internal or external and as agentic or not, identify bug fixes, and compare the apps with popular projects from the pre-AI era. Within six weeks, the seven apps of the first wave reach about half a million lines of code and 300 commit authors on average, a number of authors the comparison projects reach only after about three years. The initial code base was generated almost entirely with agents, before external contributors took over most of the work. About a third of all commits and pull requests are bug fixes, roughly twice the share in the comparison projects. This suggests a new way to start open-source projects, in which agents generate the code first and the community fixes and extends it together.
\end{abstract}


\section{Introduction}

Since the introduction of LLM-based systems in software engineering, for example through GitHub Copilot (2021) and ChatGPT (2022), their role has changed considerably. Initially, they completed code \cite{ziegler2022productivity,sobania2022choose} or helped in the chat with bug fixing \cite{sobania2023analysis}, and developers often simply copied the generated code by hand into their project. Today, agents work directly on entire repositories. In doing so, they change multiple files in one step, make design decisions, and execute tests in order to check the generated code \cite{yang2024swe}. On platforms such as GitHub, this has been reflected in a sharp increase in commits in 2026~\cite{github2026octoverse}.

\begin{figure}[t]
  \centering
  \tcbox[enhanced, sharp corners, boxrule=0pt, boxsep=0pt,
         left=0pt, right=0pt, top=0pt, bottom=0pt,
         colback=white, drop fuzzy shadow=black!40]{%
    \includegraphics[width=0.93\columnwidth]{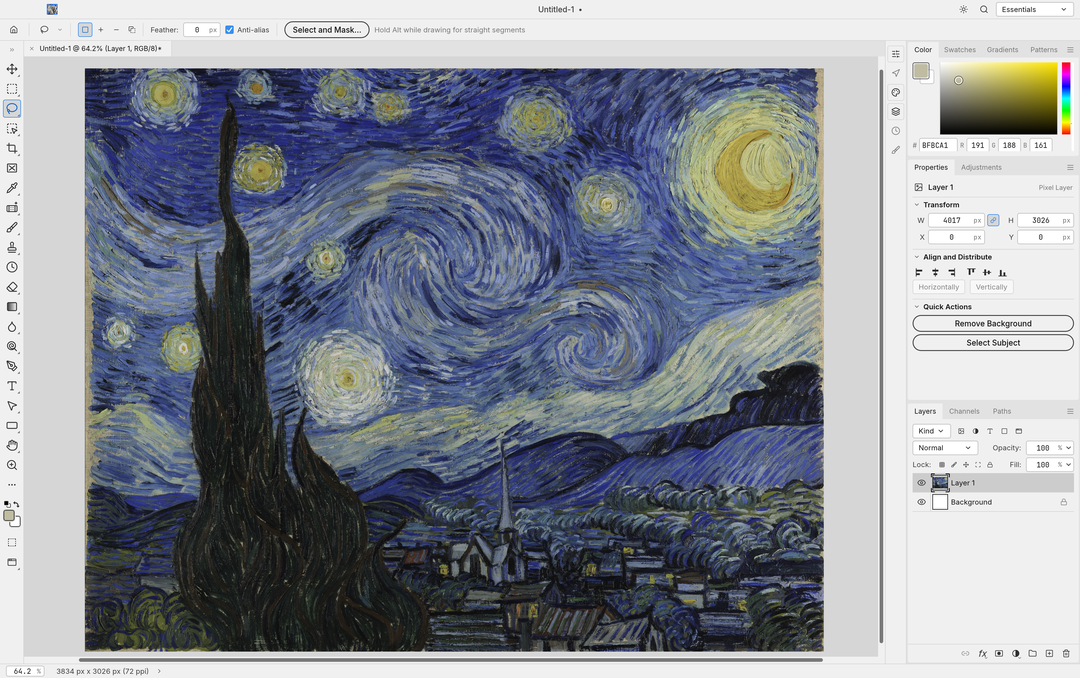}%
  }
  \caption{Screenshot of the PhotoCraft app. The example image shows Vincent van Gogh’s \textit{The Starry Night} (1889, public domain, Wikimedia Commons).}
  \label{fig:user_interface}
\end{figure}

To study how collaboration works under these conditions, a project is needed that was developed with agents from the start and in public with many contributors. The ArtCraft project~\cite{artcraft2026github} offers such an opportunity. At the end of September 2026, a small core team began to develop open-source replicas of major Adobe Creative Suite applications in Rust, using agentic tools for the development \cite{orland2026softwareover}. For example, Fig.~\ref{fig:user_interface} shows the GUI of PhotoCraft, which aims for feature parity with Adobe Photoshop and is one of the project's most popular applications. Within just a few days, further apps were added, including replicas of Office applications (WordCraft, DeckCraft, and GridCraft).

The project was first discussed in forums such as Hacker News~\cite{hn2026artcraft,hn2026cleanroom}, and shortly afterwards tech media such as Ars Technica~\cite{orland2026softwareover} and Gizmodo~\cite{pearl2026vibecoded} also reported on it. Within just a few days, hundreds of external contributors joined, many of whom worked with agents themselves. Malo et al.~\cite{malo2026customer} mention the ArtCraft project as an example of how coding agents could shift the make-or-buy decision, as rebuilding commercial software may become an alternative to buying it. However, how such replicas are created and how contributors collaborate on them has, to our knowledge, not yet been studied.

This collaboration is of particular interest because newcomers to open-source projects face considerable barriers to their first contribution~\cite{steinmacher2015systematic}, while LLM-based tools are valued for providing a starting point instead of a blank page~\cite{vaithilingam2022expectation}.
In the ArtCraft project, a small team uses agents to provide a large code base within a short time and invites the community to extend it and fix bugs. This raises several questions: Does the community take up such an offer when it no longer has to start from a blank page? What share do internal and external contributors have in the ongoing development? How does attention in forums and media influence the project's development? And do such projects grow faster than traditional open-source projects developed without AI agents?

The goal of this paper is to analyze the beginning of the ArtCraft project and compare it with traditionally developed open-source software. We aim to understand who contributes to the apps, what share of the contributions can be attributed to agents, as well as how contributions change with public attention.

Therefore, we apply mining software repositories~\cite{hassan2008road,hemmati2013msr} methods to the first 13 apps of the ArtCraft project. We collect the data of the complete Git history and GitHub data such as pull requests (PR) for the project's applications up to November 13, 2026. We classify each commit and PR by whether it comes from an internal or external contributor and whether it can be attributed to an agent. Further, we identify bug fixes by using text-based rules. In addition to that, we also compare the growth in functions and commit authors with that of 70 pre-AI open-source projects started directly on GitHub (ten per year from 2014 to 2020).

We find that before the first forum posts, almost all commits come from the core team using agents. After the start of media coverage, external contributions dominate, peaking at about 1,500 commits and PRs per day in the launch wave. Of the agent-attributed commits, over 95\% name Claude, mostly with Opus 5.5 as the used model. Within six weeks, the launch wave apps reach a mean of over 500,000 SLOC and about 300 commit authors. The pre-AI projects reach this number of commit authors only after about three years on average, and their mean number of functions remains below that of the launch wave apps. We find further, that after an initial generation phase, more than a third of PRs and commits are bug fixes.

\section{Methodology}

In this section, we present our research questions and describe how we collected and analyzed the Git history and GitHub data of the ArtCraft apps and selected the comparison projects.

\subsection{Research Questions}

\begin{itemize}
\item\textbf{RQ1: Project size and contributors.} How do code size and the number of commit authors, opened PRs, and opened issues of the ArtCraft apps grow in the first weeks, compared to GitHub projects from the pre-AI era? 

\item\textbf{RQ2: Media coverage.} How does community participation change after the project receives attention in forums and tech media?

\item\textbf{RQ3: Incorporation of agents.} Which share of contributions is made by internal and external contributors? How does this share evolve over the course of the project, and which agents are used?

\item\textbf{RQ4: Share of bug fixes.} How large is the share of bug fixes among commits and pull requests over time? How does this share compare to projects from the pre-AI era?

\end{itemize}

\begin{figure}
  \centering
  \includegraphics[width=0.9\columnwidth]{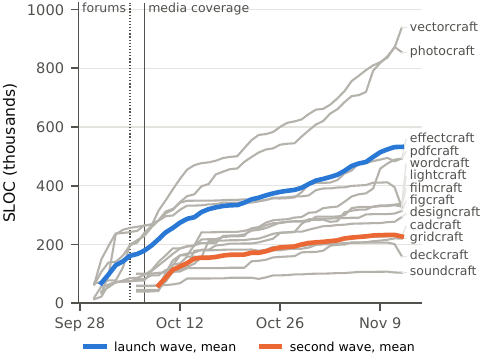}
  \caption{SLOC over time for all 13 ArtCraft apps. The blue and the orange lines represent the mean for the launch and the second wave of apps, respectively.}
  \label{fig:loc}
\end{figure}

\begin{figure*}[t]
  \centering
  \includegraphics{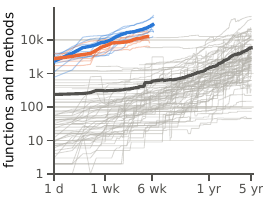}\hfill
  \includegraphics{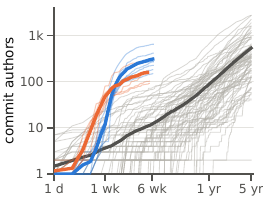}\hfill
  \includegraphics{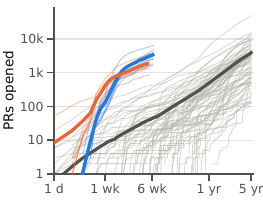}\hfill
  \includegraphics{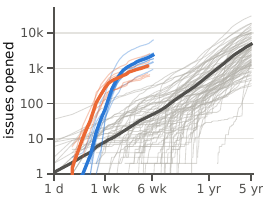}\\[0.3ex]
  \includegraphics{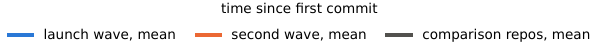}
  \caption{Functions and methods, commit authors, and cumulative opened PRs and issues of the ArtCraft apps and the 70 comparison repositories in the first five years since the first commit. Both axes are logarithmic. Thin lines show single repositories, thick lines are means.}
  \label{fig:growth}
\end{figure*}

\subsection{Data Collection and Analysis}

We consider the 13 apps of the ArtCraft project that were created in two waves. The seven apps of the launch wave have their first commit on September 30 or October 1, 2026, and the six apps of the second wave between October 6 and 9. For each app, we clone the full repository and retrieve further information via the GitHub API (e.g., PRs).

Each commit and each PR is classified by whether it comes from an internal or an external contributor. A contributor is internal if they have at least triage rights. Contributors are considered internal from the first evidence of these rights onward. We do not assign bots to either group.

For each commit and PR, we determine whether it can be attributed to an agent based on certain agentic traces~\cite{robbes2026agentic}.
These include \texttt{Co-Authored-By} trailers that name an agent, an agent as the commit author, notes such as \enquote{Generated with \ldots}, and branch names used by agents such as \texttt{claude/} or \texttt{codex/}. A PR is considered agentic if one of its commits is agentic or if its branch or description points to an agent.

We identify bug fixes using simple text rules, similar to the literature~\cite{ray2014large}. A PR is considered a bug fix if 1)~its title starts with \texttt{fix:}, \texttt{bugfix:}, or \texttt{hotfix:} or with the word \emph{fix}, \emph{fixes}, or \emph{fixed}, 2)~its title contains an error term (fix, bug, crash, panic, regression, broken, hang, freeze, corrupt) and does not start with another type such as \texttt{feat:}, \texttt{docs:}, or \texttt{test:}, 3)~its description contains a section on the error, such as \enquote{Root cause} or \enquote{Problem} together with \enquote{Fix}, or 4)~it closes a bug issue. A commit is considered a bug fix if its subject meets rule~1 or~2 or if it belongs to a bug-fix PR.

To compare the growth of the apps with projects that started without AI assistance, we select the ten most-starred repositories for each year from 2014 to 2020, i.e., before the release of GitHub Copilot in 2021 (overall 70 projects). Our comparison focuses on the early phase of these projects, which predates AI-assisted programming. The five-year windows end in 2025 at the latest, before such tools reached their current capabilities. We exclude repositories that do not contain software (e.g., lists, tutorials, courses, or books) or whose language is not supported by our parser. We also exclude mirrors and projects whose history started before GitHub, i.e., whose earliest commit is more than 30 days older than the repository. Furthermore, we exclude projects whose code was developed somewhere else and then imported in a single step.

For the ArtCraft apps and the comparison projects, we use the same code to measure the SLOC (including test code), the number of functions and methods, and the cumulative number of commit authors, opened PRs, and opened issues. We do not count third-party code in directories such as \texttt{vendor/} or \texttt{third\_party/}, build output, or automatically generated files.

\begin{figure}
  \centering
  \includegraphics[width=0.9\columnwidth]{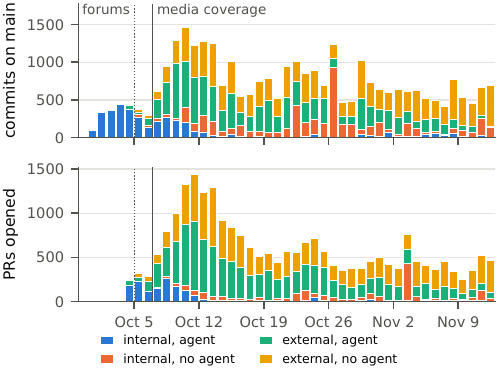}
  \caption{Number of commits and PRs over time for the seven apps from the launch wave, split by contributor type (internal/external) and agent usage.}
  \label{fig:commits_prs_launch}
\end{figure}

\section{Results}

In this section, we present our results and answer the presented research questions.

\begin{figure}
  \centering
  \includegraphics[width=0.9\columnwidth]{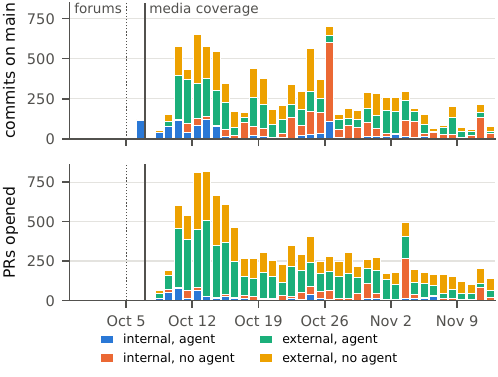}
  \caption{Number of commits and PRs over time for the six apps from the second wave, split by contributor type (internal/external) and agent usage.}
  \label{fig:commits_prs_second}
\end{figure}

\subsection{Project Growth}

To answer RQ1, we investigate how the ArtCraft projects grow over time in terms of project size and community contributions and how they compare to open-source projects from the pre-AI era.

Fig.~\ref{fig:loc} shows the mean SLOC over the first six weeks of the ArtCraft projects for the launch (blue) and second (orange) wave.
Both waves start between 50,000 and 100,000 SLOC and rise steadily from there. 
The launch wave reaches a mean of over 500,000 SLOC in the first six weeks with around 900,000 SLOC for the two largest applications (VectorCraft and PhotoCraft).
The applications in the second wave are somewhat smaller, reaching up to 500,000 SLOC with a mean of 200,000 SLOC.

Additionally, we investigate how the growth of the ArtCraft project compares to other popular open-source projects from the pre-AI era. 
Fig.~\ref{fig:growth} shows, on logarithmic scale, the number of functions and methods, the number of commit authors, and the number of opened PRs and issues over time since the first commit of a project for the launch and second wave of ArtCraft and the pre-AI era projects.

In terms of project size, measured as the number of functions and methods in a project, the ArtCraft projects start an order of magnitude larger than the pre-AI projects, and, after just six weeks, reach a size that the pre-AI projects do not reach even after five years.

The community engagement, in terms of commit authors, opened PRs, and opened issues, also grows quickly compared to the pre-AI projects as well. After just six weeks, about 300 authors committed to the main branch, a number the pre-AI projects only reach after three years on average. Similarly, the number of opened PRs and opened issues reaches over 1,000 each after just six weeks, about two orders of magnitude higher than the pre-AI projects in the same time frame.

\begin{rqanswer}{1}
The ArtCraft projects grow much faster than comparable open-source projects from the pre-AI era and reach levels of project size and community contributions after just six weeks that took other projects multiple years. 
\end{rqanswer}

\subsection{The Influence of Media Coverage}

Next, we analyze how contributions change with the attention in forums and media (RQ2).
Fig.~\ref{fig:commits_prs_launch} shows the internal and external commits to main and opened PRs over time for the launch wave of the ArtCraft project. 
The commits before the forum discussions (left to the dotted line) are mostly internal commits. With the start of forum discussions, we observe a small but noticeable increase in external contributions. With the tech media coverage (right of the solid line), external contributions increase strongly from 500 to about 1,500 commits and PRs per day each within four days. Then the external contributions start to slowly decline, but from this point onward most commits and PRs are from external contributors.

\begin{rqanswer}{2}
External contributions to ArtCraft increase slightly with the first forum discussions and strongly with the start of tech media coverage, and slowly decline thereafter.
\end{rqanswer}

\begin{figure}
  \centering
  \includegraphics[width=0.9\columnwidth]{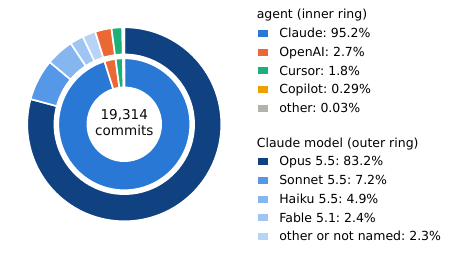}
  \caption{The inner ring shows the share of agent families used for the commits for all 13 ArtCraft apps. The outer ring provides further details for different models used with Claude. }
  \label{fig:which_agents}
\end{figure}

\begin{figure}[b]
  \centering
  \includegraphics[width=0.9\columnwidth]{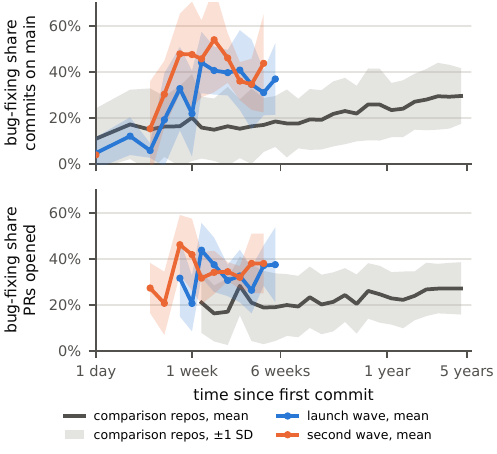}
  \caption{Share of bug-fixing commits (top) and opened PRs (bottom) since the first commit, ArtCraft apps by wave vs. 70 comparison repositories. Lines show the mean per-repository share in logarithmic time bins (sparse bins are omitted).}
  \label{fig:bugfixes}
\end{figure}

\subsection{Incorporation of Agents}

Since ArtCraft is best known for its agentic development, RQ3 examines how agents are actually used in the project.
Fig.~\ref{fig:commits_prs_launch} and Fig.~\ref{fig:commits_prs_second} show internal and external contributions over time, split into agentic and non-agentic, for the launch and second wave, respectively. 
In both waves, contributions start nearly exclusively with internal commits by agents. 
After this initial agentic phase, the internal use of agents gradually declines. 
By October 12, nearly all internal contributions in the first wave do not have any agentic traces, and the second wave reaches this point shortly after. This suggests that the initial code base was generated predominantly by agents.
External contributions, which begin after the internal agentic phase, rely heavily on agents. However, the share of contributions with agentic traces also declines over time in both waves.

Fig.~\ref{fig:which_agents} shows which agents are used in the ArtCraft project, aggregated across both waves and internal and external contributions. Most agentic commits are done using Anthropic's Claude models (95.2\%). Other agents (such as OpenAI Codex, Cursor, and GitHub Copilot) are rarely used. Within the Claude model family, Opus 5.5 is the most frequently used model (83.2\%).

\begin{rqanswer}{3}
Agents are used almost exclusively at the start. Afterwards, both agentic and contributions without agentic traces are made, but the share of contributions with agentic traces declines over time. This is first observed for internal contributions and later on for external contributions. Within the agentic contributions, Anthropic's Opus~5.5 dominates.  
\end{rqanswer}

\subsection{The Role of Bug Fixes}

Since agents produced much of the initial ArtCraft code base, we analyze the share of bug fixes among contributions and compare it to pre-AI era projects (RQ4) to gain a deeper understanding of the collaborative development.

Fig.~\ref{fig:bugfixes} shows the mean share of bug fixes in commits to main and opened PRs over time since each project's first commit for the launch and second wave of ArtCraft compared to the pre-AI era projects.
In the first few days of the ArtCraft project, the share of bug fixes in the commits is low. Afterwards, the share rises sharply to between 30\% and 40\%. 
For the PRs, the ArtCraft project starts with a bug-fix share of around 40\% and never drops below 30\%.
Comparable projects from the pre-AI era start with about half the share of bug fixes in their commits and PRs, and while the share slowly increases, it does not reach the level of the ArtCraft apps within the first years.

\begin{rqanswer}{4}
After an initial generation phase, the share of bug fixes in commits and PRs rises sharply and stabilizes between 30\% and 40\%, up to twice that of comparable pre-AI era projects.
\end{rqanswer}

\subsection{Discussion and Implications}

The ArtCraft project grew at unprecedented speed in project size and community contributions. While media coverage certainly played a role in this, our results reveal that the project also grew faster than comparable projects from the pre-AI era before the media coverage. Much of this initial growth can be attributed to agentic contributions. This can have several effects: First, it lowers the barrier to entry for external contributors by providing a starting point instead of a blank page. Second, the larger share of bug fixes compared to pre-AI projects suggests that this generated starting point requires more fixing. Lastly, while the initial stages of both internal and external contributions are dominated by agents, the share of contributions with agentic traces declines over time. A possible explanation is that agents can implement straightforward features and fix easy bugs early in large quantities, but more complex features and bug fixes require human contributions.

Overall, we argue that agents can help to get open-source projects off the ground and into a healthy state way faster than it was possible before. This could be a promising direction for the future of open-source software development. However, ArtCraft is a special case, as its apps rebuild existing software, so many design decisions were already made. Whether agents are equally effective in projects without such a template remains an open question for future work.

\section{Threats to Validity}

Our analysis covers only the first weeks of the ArtCraft project. How the project develops and whether the participation of the community remains at its current level has to be observed over a longer period. Furthermore, we can only attribute a contribution to an agent if the agent leaves a trace (e.g., in a commit trailer). Agents without such traces cannot be counted, so the reported shares of agentic contributions are lower bounds. However, this does not affect our conclusions, as a high share of contributions is already attributed to agents.

\section{Conclusion}
We analyzed the first six weeks of the ArtCraft project, which a small core team initially generated with agents. After six weeks, the apps of the launch wave were larger than popular pre-AI projects after five years and had about 300 commit authors, a number these projects reach only after about three years. After media coverage, external contributors made most of the contributions, many of them working with agents themselves. Between 30\% and 40\% of all commits and PRs are bug fixes, up to twice the share as in the comparison projects. Future work should study how the project and its community develop beyond the initial attention.

\section*{Acknowledgments}
We used Claude Code (Opus 5.5) to assist with the implementation of the analysis scripts, the literature search, and to draft and edit parts of the text. The authors reviewed and verified all outputs and take full responsibility for the content.

\bibliographystyle{IEEEtran}
\bibliography{references}

\end{document}